%% file: ScaleSeparatedAdS.tex
\documentclass[aps,prl,reprint,superscriptaddress,longbibliography]{revtex4-2}

\usepackage[utf8]{inputenc}
\usepackage[T1]{fontenc}
\usepackage{amsmath,amssymb}
\usepackage{graphicx}
\usepackage{alltt}
\usepackage{tikz}
\usepackage{xcolor}
\usepackage[normalem]{ulem}
\usepackage[colorlinks=true,allcolors=blue]{hyperref}

\newcommand{\letterheading}[1]{\textit{#1.}---}

\newcommand{\affLehighPhysics}{Department of Physics, Lehigh University, Bethlehem, Pennsylvania, USA}
\newcommand{\affLehighMath}{Department of Mathematics, Lehigh University, Bethlehem, Pennsylvania, USA}
\newcommand{\affIFT}{Instituto de F\'isica Te\'orica UAM-CSIC, Madrid, Spain}
\newcommand{\affGGI}{Galileo Galilei Institute for Theoretical Physics, INFN, Florence, Italy}
\newcommand{\affLeuvenPhysics}{Instituut voor Theoretische Fysica, KU Leuven, Leuven, Belgium}
\newcommand{\affLGI}{Leuven Gravity Institute, Leuven, Belgium}
\newcommand{\affLeuvenMath}{Department of Mathematics, KU Leuven, Leuven, Belgium}
\newcommand{\affLAPTh}{LAPTh, Univ.~Savoie Mont Blanc, CNRS, F-74000 Annecy, France}
\newcommand{\affPolimi}{Dipartimento di Matematica, Politecnico di Milano, Milan, Italy}
\newcommand{\affSapienza}{Dipartimento di Matematica, Sapienza Universit\`a di Roma, Rome, Italy}
\newcommand{\affMPP}{Max-Planck-Institut f\"ur Physik (Werner-Heisenberg-Institut), Garching, Germany}
\newcommand{\affOxford}{Mathematical Institute, University of Oxford, Oxford, United Kingdom}
\newcommand{\affAlbany}{Department of Physics, SUNY Albany, Albany, New York, USA}
\newcommand{\affBicocca}{Dipartimento di Matematica and INFN, Università degli Studi di Milano-Bicocca, Milan, Italy}
\newcommand{\affTokyo}{Kavli IPMU (WPI), UTIAS, The University of Tokyo, Kashiwa, Chiba, Japan}

\begin{document}


\title{Collapsing Einstein spaces, spectral gaps and scale separation}

\author{Aravind~Aikot}
\affiliation{\affLehighPhysics}
\author{Fien~Apers}
\affiliation{\affIFT}
\author{Valentina~Bevilacqua}
\affiliation{\affGGI}
\author{Huai-Dong~Cao}
\affiliation{\affLehighMath}
\author{Niccol\`o~Cribiori}
\affiliation{\affLeuvenPhysics}
\author{G.~Bruno~De~Luca}
\affiliation{\affLAPTh}
\author{Nicol\`o~De~Ponti}
\affiliation{\affPolimi}
\author{Lorenzo~Foscolo}
\affiliation{\affSapienza}
\author{Andrea~Mondino}
\affiliation{\affOxford}
\author{Muthusamy~Rajaguru}
\affiliation{\affIFT}
\author{Filippo~Revello}
\affiliation{\affLeuvenPhysics}
\affiliation{\affLGI}
\author{Hassaan~Saleem}
\affiliation{\affAlbany}
\author{Alessandro~Tomasiello}
\affiliation{\affBicocca}
\author{Georgios~Tringas}
\affiliation{\affLeuvenPhysics}
\author{Joeri~Van~der~Veken}
\affiliation{\affLeuvenMath}
\author{Vincent~Van~Hemelryck}
\affiliation{\affMPP}
\author{Thomas~Van~Riet}
\email[Contact author: ]{thomas.vanriet@kuleuven.be}
\affiliation{\affLeuvenPhysics}
\author{Victoria~Venken}
\affiliation{\affTokyo}
\author{Timm~Wrase}
\email[Contact author: ]{timm.wrase@lehigh.edu}
\affiliation{\affLehighPhysics}
\author{Marco~Zambon}
\affiliation{\affLeuvenMath}


\date{\today}

\begin{abstract}
We announce a machine-checked proof, in the Lean theorem prover, that closed seven-dimensional Einstein spaces with fixed positive Einstein constant can have arbitrarily small diameter. The spaces are the internal spaces of smooth 11-dimensional uplifts of type IIA orientifold vacua, and give supersymmetric anti-de Sitter (AdS$_4$) vacua with an unbounded spin-two gap, contrary to a conjectured universal bound. We discuss implications for holography.
\end{abstract}

\maketitle

\letterheading{Introduction}String theory naturally incorporates extra spatial dimensions, which have so far escaped observation. These extra dimensions form a compact manifold with a characteristic length $L_{\mathrm{KK}}$. A universe with a cosmological constant $\Lambda$ has a second intrinsic length, its curvature radius $L_{\Lambda}$, and physics appears four-dimensional only if $L_{\mathrm{KK}}$ and $L_{\Lambda}$ satisfy what is known as \emph{scale separation}
\begin{equation}\label{eq:separation}
L_{\mathrm{KK}}\ll L_{\Lambda}\,.
\end{equation}
Whether a theory of quantum gravity allows such a separation of scales, and by which mechanism, is a basic question for string compactifications~\cite{Coudarchet:2023mfs, VanRiet:2023pnx} and for the program of determining the effective quantum theories that can be consistently coupled to gravity~\cite{Vafa:2005ui, Palti:2019pca}.

The question is sharpest for anti-de Sitter (AdS) vacua, where the AdS/CFT correspondence translates it into a question about conformal field theories (CFTs). Kaluza--Klein (KK) excitations of mass $m\sim1/L_{\mathrm{KK}}$ are dual to operators of dimension $\Delta\sim m L_{\Lambda}\sim L_{\Lambda}/L_{\mathrm{KK}}$, so that scale separation corresponds to a large gap in the spectrum of single-trace operator dimensions above a finite set of light operators. Whether CFTs with this property exist, and hence whether quantum gravity in AdS can be genuinely lower-dimensional, is a long-standing open problem~\cite{Heemskerk:2009pn, El-Showk:2011yvt, Polchinski:2009ch, Alday:2019qrf}. In all established examples of the correspondence, such as AdS$_4\times S^7$ and AdS$_5\times S^5$~\cite{Freund:1980xh}, the internal space is as large as AdS itself. The obstacle is visible already in the classical field equations, which tie the curvature of the internal space to that of AdS~\cite{Gautason:2015tig, DeLuca:2021mcj}.

Proposals for scale-separated vacua do exist. The first classical examples~\cite{DeWolfe:2005uu, Camara:2005dc, Acharya:2006ne} rely on orientifold planes, extended objects of negative tension, which in these constructions are approximated as distributed uniformly (``smeared'') over the internal space. The existence of corresponding solutions with localized sources has been debated
for two decades~\cite{Banks:2006hg, Junghans:2020acz, Marchesano:2020qvg, Junghans:2023yue, Aikot:2026hhl}. No holographic dual of these vacua is known. The supergravity solutions nevertheless determine properties that any dual CFT would need to have, such as the dimensions of its light operators~\cite{Aharony:2008wz, Conlon:2021cjk, Apers:2022tfm}, with further consistency conditions proposed in Refs.~\cite{Bobev:2025yxp, Revello:2026eqp}.

A precise and influential conjecture that would exclude scale separation in a large class of AdS vacua, and that led to this collaboration, is due to Collins, Jafferis, Vafa, Xu, and Yau (CJVXY)~\cite{Collins:2022nux}. They proved that in large classes of holographic CFTs the dimension of the lightest nontrivial single-trace spin-two operator, which is dual to the lightest KK graviton, is bounded above by a universal constant. Motivated by these examples, they conjectured that an Einstein space of fixed positive Einstein constant cannot have an arbitrarily small diameter.

In this Letter we show that this conjecture is not correct in general, but we expect it to hold for all Sasaki--Einstein spaces. We present an infinite family of seven-dimensional Einstein spaces with $\mathrm{Ric}=6g$, labeled by an integer $N$, whose diameter tends to zero as $N\to\infty$. When used as compactification spaces of eleven-dimensional supergravity this leads to an infinite family of supersymmetric AdS$_4$ vacua whose internal spaces are smooth, involve no localized sources, and have a diameter that decreases as $N^{-1/2}$ in units of the AdS radius. The mass of the lightest KK graviton grows as $N^{1/2}$ in the same units. The solutions are the strong-coupling completion of type IIA orientifold vacua~\cite{Cribiori:2021djm, VanHemelryck:2024bas}, in which the orientifold planes dissolve into smooth geometry~\cite{Seiberg:1996nz, Sen:1997kz}. The existence proof is long, and we have formalized it in the Lean theorem prover~\cite{Moura_2021, The_mathlib_Community_2020}; the formal statement is reproduced in \hyperref[app:lean]{Appendix~A} of the End Matter. It disproves the conjecture and establishes scale separation in the spin-two sector. Our solutions preserve the minimal amount of supersymmetry, whereas vacua of this type with extended supersymmetry have Sasaki--Einstein internal spaces~\cite{Acharya:1998db}. For such vacua the spin-two gap is thus unbounded with minimal supersymmetry and is expected to be bounded with extended supersymmetry. A human-language version of the existence proof will appear in a companion paper~\cite{EGAPS:proof}, and the Sasaki--Einstein case will be treated separately~\cite{EGAPS:sasaki}.
\vspace{0.3cm}

\letterheading{Scale separation and the spin-two gap}Consider eleven-dimensional supergravity on AdS$_4\times M_7$ with a four-form flux proportional to the volume form of AdS$_4$~\cite{Freund:1980xh}. The field equations require the metric $g$ on the compact space $M_7$ to be an Einstein metric of positive Ricci curvature. We normalize it as on the round sphere of unit radius,
\begin{equation}\label{eq:Einstein}
\mathrm{Ric}(g)=6\,g\,,
\end{equation}
so that the AdS radius is $L_{\Lambda}=1/2$. The curvature of the internal space is thus fixed in AdS units, and it is tempting to conclude that its size is fixed as well. However, the masses of the KK modes are not determined by the curvature. The massive gravitons in four dimensions correspond to the eigenfunctions of the scalar Laplacian on $M_7$~\cite{Bachas:2011xa}. An eigenvalue $\lambda$ gives a graviton of mass $m^2=\lambda$, which is dual to a single-trace spin-two primary operator of dimension
\begin{equation}\label{eq:Delta}
\Delta=\frac{3}{2}+\frac{1}{2}\sqrt{9+\lambda}\,.
\end{equation}
For $S^7$ the lowest nonzero eigenvalue is $\lambda_1=7$, which gives $\Delta=7/2$. On a seven-dimensional space of nonnegative Ricci curvature, $\lambda_1$ is controlled by the diameter $D$, the largest distance between two points~\cite{ZhongYang, Cheng1975},
\begin{equation}\label{eq:lambdaD}
\frac{\pi^2}{D^2}\le\lambda_1\le\frac{154}{D^2}\,.
\end{equation}
This means that the KK scale is set by the diameter of the internal space and not by its curvature radius, and that the lightest single-trace spin-two operator other than the stress tensor is heavy precisely when the diameter is small~\cite{DeLuca:2021mcj, DeLuca:2021ojx, Luca:2022inb}.

The conjecture of CJVXY asserts that this cannot happen. For every dimension $n$ there should be a constant $c_n>0$ such that every compact Einstein space with $\mathrm{Ric}(g)=(n-1)\,g$ has diameter $D\ge c_n$~\cite{Collins:2022nux}. By the analog of Eq.~\eqref{eq:lambdaD} in $n$ dimensions this is equivalent to a universal upper bound on $\lambda_1$, and hence on the dimension of the lightest single-trace spin-two operator. The conjecture is known to hold for several classes of Sasaki--Einstein
spaces~\cite{Collins:2022nux} and for spherical space forms~\cite{Greenwald:2000,Gorodski:2023}. These classes contain the
internal spaces of some of the best-understood supersymmetric examples
of the AdS/CFT correspondence. 
\vspace{0.3cm}

\letterheading{Solutions with a small internal space}Our construction starts from AdS$_4$ vacua of type IIA string theory without Romans mass~\cite{Cribiori:2021djm}, which are related by dualities~\cite{Banks:2006hg} to the classical flux vacua of Ref.~\cite{DeWolfe:2005uu}. The six internal dimensions form a twisted torus, a two-torus fibered over a four-torus~\cite{Caviezel:2008ik}, and O6-planes wrap three of these dimensions. The solutions are supported by Ramond--Ramond two-form and six-form flux. When the number of flux quanta through the base, which is proportional to an integer $N$, is large, they are scale separated for smeared O6-planes, $L_{\mathrm{KK}}/L_{\Lambda}\sim N^{-1/2}$. The string coupling can be made large by increasing the six-form flux, and the appropriate description is then eleven-dimensional~\cite{Cribiori:2021djm}. In M-theory the two-form flux becomes the curvature of the eleventh dimension, a circle fibered over the six-dimensional space, and each O6-plane is replaced by a smooth four-dimensional geometry, the Atiyah--Hitchin manifold~\cite{Atiyah:1988jp, Seiberg:1996nz, Sen:1997kz}. The negative-tension sources thus turn into pure geometry, and one expects a solution AdS$_4\times M_7$ of the type described above, without any sources.

Supersymmetry requires that $M_7$ carries a three-form $\varphi$, known as a $G_2$-structure, which determines the metric $g$ and satisfies
\begin{equation}\label{eq:np}
\mathrm{d}\varphi=4\star\varphi\,.
\end{equation}
A $G_2$-structure that obeys this equation is called nearly parallel, and a space that carries one is said to have weak $G_2$ holonomy. Such a space satisfies Eq.~\eqref{eq:Einstein} and admits a Killing spinor, so that for the appropriate sign of the four-form flux the vacuum preserves at least $\mathcal{N}=1$ supersymmetry in four dimensions~\cite{Awada:1982pk, Duff:1986hr, Friedrich:1997wwr}. At first order in the backreaction of the O6-planes a solution of Eq.~\eqref{eq:np} was found in Ref.~\cite{VanHemelryck:2024bas}. Two obstacles remained.  In the original model, the O6-planes intersect in orbifold singularities, and the resolution of these singularities complicates the lift to M-theory. Moreover, a first-order analysis cannot decide whether an exact solution exists.

We overcome both obstacles. First, we use a variant of the orientifold in which the orbifold group acts freely, because its generators are combined with translations as in shift orbifolds~\cite{Blumenhagen:2006ab}. This model has four O6-planes that do not intersect, no orbifold singularities, and no D6-branes. For every positive integer $N$ its lift to M-theory defines a smooth compact seven-dimensional manifold $M_N$, which is a circle fibration over the six-dimensional space away from the O6-planes and is completed by Atiyah--Hitchin manifolds along them. Second, we show that exact solutions of Eq.~\eqref{eq:np} exist on spaces of this kind and that their diameter can be made arbitrarily small. The formally verified statement is the following.

\emph{Theorem (formally verified).} For every $\epsilon>0$ there is a compact, connected, smooth seven-manifold with a three-form $\varphi$ that solves Eq.~\eqref{eq:np}, whose metric satisfies Eq.~\eqref{eq:Einstein} and has diameter smaller than $\epsilon$.

The Theorem by itself contradicts the conjecture of CJVXY in dimension seven. The companion paper~\cite{EGAPS:proof} identifies the spaces of the Theorem with $M_N$ for large $N$. These manifolds have third Betti number $b_3=3$~\cite{EGAPS:proof}, whereas $b_3$ of a compact Sasakian seven-manifold is even~\cite{BlairGoldberg:1967}. They are therefore not Sasaki--Einstein, so that the supersymmetry is exactly $\mathcal{N}=1$~\cite{Friedrich:1997wwr}. Their length scales follow those of the smeared solution~\cite{Cribiori:2021djm, VanHemelryck:2024bas}, with internal size of order $N^{-1/2}$ in AdS units (\hyperref[app:geometry]{Appendix~B}). The human-language proof~\cite{EGAPS:proof} gives the precise asymptotics of the diameter and of the first positive Laplace eigenvalue of $(M_N,g_N)$ at large $N$,
\begin{equation}\label{eq:asymptotics}
D\simeq\sqrt{\frac{3}{20N}}\,,\qquad \lambda_1\simeq\frac{80\pi^2}{3}\,N\,,
\end{equation}
where $\simeq$ denotes equality up to a factor that tends to one as $N\to\infty$. For comparison, the round $S^7$ has $D=\pi$ and $\lambda_1=7$, so that the internal space of AdS$_4\times M_N$ is smaller than that of AdS$_4\times S^7$ by a factor of about $0.12\,N^{-1/2}$.

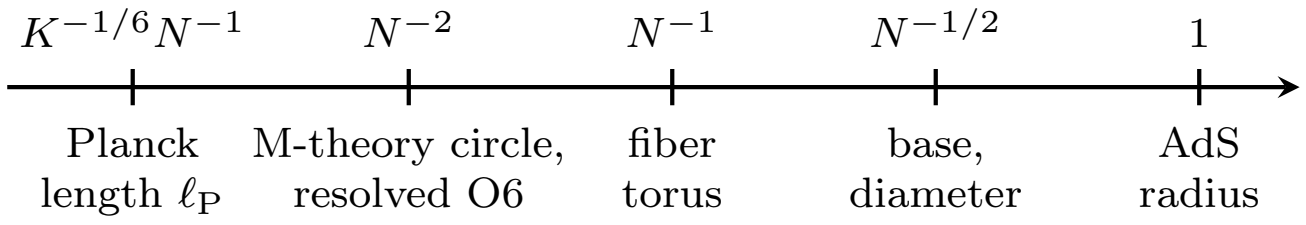
\begin{figure}[t]
\centering
\begin{tikzpicture}[x=0.096\columnwidth,y=1cm,>=stealth,font=\footnotesize]
\draw[->,thick] (0,0) -- (10.3,0);
\foreach \x in {1.0,3.2,5.3,7.4,9.5} \draw[thick] (\x,0.12) -- (\x,-0.12);
\node[above] at (1.0,0.15) {$K^{-1/6}N^{-1}$};
\node[below,align=center] at (1.0,-0.15) {Planck\\length $\ell_{\mathrm{P}}$};
\node[above] at (3.2,0.15) {$N^{-2}$};
\node[below,align=center] at (3.2,-0.15) {M-theory circle,\\resolved O6};
\node[above] at (5.3,0.15) {$N^{-1}$};
\node[below,align=center] at (5.3,-0.15) {fiber\\torus};
\node[above] at (7.4,0.15) {$N^{-1/2}$};
\node[below,align=center] at (7.4,-0.15) {base,\\diameter};
\node[above] at (9.5,0.15) {$1$};
\node[below,align=center] at (9.5,-0.15) {AdS\\radius};
\end{tikzpicture}
\caption{Length scales of the solutions AdS$_4\times M_N$ in units of the AdS radius (logarithmic, not to scale). The internal space is smaller than AdS by a factor of order $N^{-1/2}$. The validity of supergravity requires that the smallest internal scale exceeds the eleven-dimensional Planck length $\ell_{\mathrm{P}}$, Eq.~\eqref{eq:validity}.}
\label{fig:scales}
\end{figure}

The proof is a gluing argument of the kind used to construct Ricci-flat metrics on collapsing K3 surfaces~\cite{Foscolo:2016tgm} and compact spaces of special holonomy~\cite{Joyce}. The internal space has three length scales, the M-theory circle, the fiber torus and the base, which are of order $N^{-2}$, $N^{-1}$ and $N^{-1/2}$ in units of the AdS radius (Fig.~\ref{fig:scales}). Away from the O6-planes, the lift of the smeared solution, corrected by the long-range fields of the localized sources~\cite{Junghans:2020acz, Marchesano:2020qvg, Cribiori:2021djm, VanHemelryck:2024bas}, provides an approximate solution, which violates Eq.~\eqref{eq:np} only by an error that vanishes as $N\to\infty$. Near each O6-plane it matches the product of flat space and the Atiyah--Hitchin manifold. We show that the linearized equations can be inverted with bounds that are uniform in $N$, although the geometry degenerates, and by iteration we correct the approximate solution to an exact solution of Eq.~\eqref{eq:np} for every sufficiently large $N$. The analysis is simplified considerably by the fact that the supersymmetry condition~\eqref{eq:np} is a first-order equation. As $N\to\infty$, the spaces $M_N$, with lengths measured in units of the base size, collapse onto
the four-dimensional flat base orbifold, with normalized volume measures
on both spaces. Direct comparisons of distances and Rayleigh quotients
with those on the base yield Eq.~\eqref{eq:asymptotics}.

\vspace{0.3cm}

\letterheading{Formal verification}Existence proofs by gluing are long and technically demanding, and the present one, in which the geometry degenerates on three different scales, is no exception~\cite{EGAPS:proof}. We have therefore formalized it in Lean~4~\cite{Moura_2021}, a proof assistant in which every logical step is checked by a small trusted kernel, building on the libraries Mathlib~\cite{The_mathlib_Community_2020} and Tau Ceti~\cite{TauCeti}, the latter itself written with AI assistance. The formalization proves a Lean version of the theorem above. The formal proof comprises about 344\,000 lines. It constructs the required Atiyah--Hitchin geometry explicitly, includes all analytic estimates, contains no unproven hypotheses, and uses only the three standard axioms of Lean. The formal statement is short and is reproduced in \hyperref[app:lean]{Appendix~A} of the End Matter, and the sources are publicly available~\cite{EGAPS:lean}. By Eq.~\eqref{eq:lambdaD} the verified theorem implies that $\lambda_1$ is unbounded, and it therefore disproves the conjecture of CJVXY. The formalization was carried out with extensive use of artificial intelligence, as described at the end of this Letter.

The asymptotic formulas~\eqref{eq:asymptotics}, the Betti number $b_3$ and the identification of the formally constructed spaces with the lift of the type IIA vacua are not part of the formal statement. They are derived in the companion paper~\cite{EGAPS:proof}, whose human verification is in progress; the $N$-scaling of Eq.~\eqref{eq:asymptotics} agrees with the earlier analysis of the smeared and first-order solutions~\cite{Cribiori:2021djm, VanHemelryck:2024bas}. The equivalence between Eq.~\eqref{eq:np} and the existence of a Killing spinor, and hence supersymmetry, is a standard result~\cite{Friedrich:1997wwr, Bar:1993gpi}.
\vspace{0.3cm}

\letterheading{Holographic interpretation}The solutions AdS$_4\times M_N$ depend on two integers, for the family with equal base fluxes considered here. The first, $N$, fixes the shape of the internal space. The second, the quantized M2 charge $K$, sets the AdS radius in units of the eleven-dimensional Planck length $\ell_{\mathrm{P}}$, with $L_{\Lambda}/\ell_{\mathrm{P}}\sim K^{1/6}N$ (Fig.~\ref{fig:scales}). The solutions describe the near-horizon region of $K$ M2-branes at the tip of the eight-dimensional cone over $M_N$, which has holonomy contained in $\mathrm{Spin}(7)$~\cite{Bar:1993gpi, Acharya:1998db}, and the AdS/CFT correspondence associates with them three-dimensional CFTs with $\mathcal{N}=1$ supersymmetry. From Eqs.~\eqref{eq:Delta} and~\eqref{eq:asymptotics}, the lightest single-trace spin-two operator other than the stress tensor, dual to the lightest massive KK graviton, has dimension
\begin{equation}\label{eq:gap}
\Delta_{\mathrm{gap}}\simeq2\pi\sqrt{\frac{5N}{3}}\,.
\end{equation}
Below this dimension the only single-trace spin-two primary operator is the stress tensor, as expected for a CFT whose gravitational dual is four-dimensional over a parametrically large range of scales; multi-trace spin-two operators, such as products of the stress tensor with light operators, have dimensions of order one. The bulk spectrum thus predicts an unbounded single-trace spin-two gap in the putative dual CFTs. Whether such duals exist has also been examined in light of the consistency conditions proposed in Refs.~\cite{Bobev:2025yxp, Revello:2026eqp}, to which we return below. It is instructive to compare with the Sasaki--Einstein spaces, for which we expect the gap to be bounded. Their dual theories have extended supersymmetry and a continuous R-symmetry, realized as an isometry of the internal space, whereas three-dimensional $\mathcal{N}=1$ theories have no continuous R-symmetry. Such a bound would thus be tied to this additional structure and not to holography as such.

The gap does not come for free. Although the Ricci curvature is fixed by Eq.~\eqref{eq:Einstein}, the full curvature is large in the regions that replace the O6-planes, whose size is of order $N^{-2}L_{\Lambda}$. Eleven-dimensional supergravity can be reliable only if these regions are large in Planck units (Fig.~\ref{fig:scales}), which requires
\begin{equation}\label{eq:validity}
K\gg N^6\,.
\end{equation}
Higher-derivative and quantum corrections to eleven-dimensional supergravity, which we do not analyze, are expected to be suppressed in this regime by positive powers of $N^6/K$. The sphere free energy $F$ of the dual CFT, which measures its number of degrees of freedom, scales as $F\sim K^{3/2}N^3$, because it is proportional to $K^{3/2}$ and to the inverse square root of the volume of the internal space~\cite{Herzog:2010hf}, which decreases as $N^{-6}$. In the regime~\eqref{eq:validity} it is therefore large, $F\gg N^{12}$, so that the distinction between single- and multi-trace operators is sharp. Together with Eq.~\eqref{eq:gap} this also implies that, in the regime described by classical supergravity, the gap grows at most as $F^{1/24}$. Scale separation is thus unbounded, but a large separation requires a correspondingly large number of degrees of freedom. The condition~\eqref{eq:validity} coincides with strong string coupling in the type IIA description. For $K\ll N^6$ the same flux quanta define a weakly coupled type IIA vacuum with O6-planes~\cite{Cribiori:2021djm}, whose fiber torus is large in string units if also $K\gg N^2$, so that the family interpolates between a perturbative string compactification with orientifold planes and a smooth solution of supergravity.
\vspace{0.3cm}

\letterheading{Scale separation and the string landscape}To our knowledge these are the first smooth, source-free, classical, supersymmetric Freund--Rubin AdS$_4$ solutions with an unbounded spin-two gap. Supersymmetry ensures their perturbative stability. They evade the arguments in Ref.~\cite{Gautason:2015tig} not through negative tension but because the diameter of the internal space is decoupled from its curvature radius. The two mechanisms are the same physics in different duality frames: a localized source of negative tension in type IIA string theory is smooth geometry in M-theory. Our result therefore also bears on the debate about classical flux vacua with orientifold planes. For type IIA vacua of the kind found in Ref.~\cite{Cribiori:2021djm}, at strong coupling, where the eleven-dimensional description applies, the backreaction of the localized O6-planes is now captured by an exact solution of eleven-dimensional supergravity, in which the M-theory circle is a fiber only away from the Atiyah--Hitchin regions.

A vacuum is scale separated in the full sense if only finitely many fields remain light. By Eq.~\eqref{eq:asymptotics} all massive gravitons are heavy. In the four-dimensional description of the smeared type IIA solution the light fields are the $\mathcal{N}=1$ supergravity multiplet and seven chiral multiplets, whose masses in AdS units do not depend on $N$ and correspond to integer operator dimensions, as in related vacua~\cite{Conlon:2021cjk, Apers:2022tfm}. We expect the same light spectrum for AdS$_4\times M_N$. Reference~\cite{Bobev:2025yxp} argued that, in an AdS vacuum with finitely many light fields, cubic couplings among fields whose dimensions satisfy $\Delta_k=\Delta_i+\Delta_j+2n$ with integer $n\ge0$ must vanish, and Ref.~\cite{Revello:2026eqp} found such couplings to be nonzero in the smeared $\mathbb{Z}_2\times\mathbb{Z}_2$ orientifold of Ref.~\cite{Cribiori:2021djm}. We expect couplings of this kind to be present in our solutions as well. This does not lead to a contradiction, as it was recently realized that the bounds of Ref.~\cite{Bobev:2025yxp} require additional assumptions~\cite{Aggarwal:2026hkw, Mouland:2026epb, inprepRevello}. A proof that no further towers of states remain light, at fixed or at intermediate scales $1\ll mL_\Lambda\ll N^{1/2}$, will be discussed elsewhere.

The spin-two tower has a mass scale $m_{\mathrm{KK}}\sim N^{1/2}|\Lambda|^{1/2}$, where $\Lambda$ is the cosmological constant, and it is parametrically heavier than $|\Lambda|^{1/2}$ along any sequence of vacua with increasing $N$. If no other tower remains light in AdS units, this is at odds with the strong form of the AdS distance conjecture~\cite{Lust:2019zwm}, which posits $m\sim|\Lambda|^{1/2}$ for supersymmetric vacua, while the general form of that conjecture, which requires a tower that becomes light as a positive power of $|\Lambda|$ in Planck units as $\Lambda\to0$, is respected. A refinement of the strong conjecture allowing for scale separation in the presence of discrete gauge symmetries was proposed in Ref.~\cite{Buratti:2020kda}.
\vspace{0.3cm}

\letterheading{Conclusions}In this Letter we have shown that the conjectured universal lower bound on the diameter at fixed positive Einstein constant~\cite{Collins:2022nux} does not hold in general. Eleven-dimensional supergravity admits smooth supersymmetric AdS$_4$ solutions whose internal space is arbitrarily small in units of the AdS radius, so that the lightest KK graviton is parametrically heavier than the AdS scale. The underlying geometric existence theorem has been formally verified in Lean. In the family that we construct, the size of the internal space decreases as the inverse square root of an integer $N$~\cite{EGAPS:proof}. The apparent need for negative-tension sources in ten dimensions~\cite{DeWolfe:2005uu, Cribiori:2021djm} thus has a purely geometric interpretation in eleven dimensions~\cite{Seiberg:1996nz, Sen:1997kz}.

The holographic duals of our solutions are not known. Identifying three-dimensional $\mathcal{N}=1$ CFTs whose gap grows without bound, or finding an obstruction that is invisible in supergravity, would sharpen our understanding of which CFTs have local gravitational duals~\cite{Heemskerk:2009pn, Polchinski:2009ch, Alday:2019qrf} and of the holographic constraints on scale separation~\cite{Perlmutter:2024noo, Bobev:2025yxp}.

It is natural to ask what replaces the conjecture. In our solutions the gap is bounded by a power of the number of degrees of freedom. On the other hand, the conjecture was proven for many cases in Ref.~\cite{Collins:2022nux}, and AI models suggested a proof that it holds for all Sasaki--Einstein manifolds. We find the argument convincing, and parts of it have been verified by hand and in Lean. Tristan Collins has informed us that he had independently obtained a similar result earlier; a joint publication is forthcoming~\cite{EGAPS:sasaki}. This suggests that universal bounds hold in the presence of extended supersymmetry. It would be interesting to study solutions without supersymmetry and vacua in other dimensions, such as the AdS$_3$ vacua of Ref.~\cite{Farakos:2020phe}.

More broadly, this work is an example of a result in theoretical physics that rests on a long mathematical argument and is delivered with a machine-checked proof. We hope that this approach will prove useful more widely.

\letterheading{Acknowledgments}\input{acknowledgments}

\vspace{0.3cm}
\letterheading{AI assistance}The construction of the solutions, the written proof~\cite{EGAPS:proof} and its Lean formalization~\cite{EGAPS:lean} were developed with extensive assistance from Claude and the generous support of Anthropic's AI for Science program. Claude proposed and carried out large parts of the mathematical argument, wrote the Lean code, performed independent cross-checks, and assisted with the writing and editing of this Letter. ChatGPT and Codex performed independent audits and cross-checks of the written proof, in the course of which gaps were identified and repaired, contributed to the analysis of the light spectrum, and reviewed a draft of this Letter. The Lean kernel verifies the proof of the formal statement. The correspondence between this statement and the intended mathematics requires separate scrutiny. We provide the formal statement and describe its underlying definitions in \hyperref[app:lean]{Appendix~A} to facilitate independent verification. The authors take full responsibility for the content of this Letter.

\letterheading{Data availability}The Lean source of the formalization and the corresponding axiom audits are openly available~\cite{EGAPS:lean}.

\bibliography{references}

\appendix
\section*{End Matter}

\phantomsection\label{app:lean}
\letterheading{Appendix A: The formal statement}In Lean~4 the verified theorem reads as follows (line breaks adjusted).
{\footnotesize
\begin{alltt}
def TargetG2 : Prop :=
  \(\forall\) \(\varepsilon\) : \(\mathbb{R}\), 0 < \(\varepsilon\) \(\to\)
    \(\exists\) X : ClosedNearlyParallelG2Manifold,
      Metric.diam (Set.univ : Set X.M) < \(\varepsilon\)
theorem G2Export.targetG2 : TargetG2
\end{alltt}
}
\noindent Here \texttt{ClosedNearlyParallelG2Manifold} is the structure that consists of a set \texttt{X.M} with a metric space structure, a smooth manifold structure modeled on $\mathbb{R}^7$ and a smooth Riemannian metric whose distance function is that of the metric space, such that \texttt{X.M} is compact and connected, the Ricci tensor of the Levi-Civita connection equals six times the metric, and there is a smooth three-form that has a $G_2$ frame in an orthonormal basis at every point and satisfies Eq.~\eqref{eq:np}. \texttt{Metric.diam} is the diameter. A second theorem shows that the Einstein equation follows from the remaining fields. The manifold, the metric, the Levi-Civita connection and the diameter are those of Mathlib~\cite{The_mathlib_Community_2020}; the curvature tensor, the Ricci tensor, differential forms, exterior derivative, Hodge star and orientation are those of Tau Ceti~\cite{TauCeti}. The command \texttt{\#print axioms} reports only \texttt{propext}, \texttt{Classical.choice} and \texttt{Quot.sound} for the theorem, and the proof has been compiled from its sources on two independent machines.

\phantomsection\label{app:geometry}
\letterheading{Appendix B: Geometry, fluxes and scales}The six-dimensional space is a compact quotient of the nilpotent group with left-invariant one-forms $\eta^1,\dots,\eta^6$ that satisfy
\begin{equation}\label{eq:MC}
\begin{aligned}
\mathrm{d}\eta^1&=-\eta^2\wedge\eta^3-\eta^4\wedge\eta^5\,, \\
\mathrm{d}\eta^6&=-\eta^2\wedge\eta^5-\eta^3\wedge\eta^4\,,
\end{aligned}
\end{equation}
and $\mathrm{d}\eta^a=0$ for $a=2,\dots,5$. The directions $1$ and $6$ span the fiber torus of size $L_T$, and the directions $2,\dots,5$ span the base of size $L_b$. In coordinates with $\eta^1=\mathrm{d}y^1-y^2\mathrm{d}y^3-y^4\mathrm{d}y^5$, $\eta^6=\mathrm{d}y^6-y^2\mathrm{d}y^5-y^3\mathrm{d}y^4$ and $\eta^a=\mathrm{d}y^a$ for $a=2,\dots,5$, the product of two group elements $x$ and $y$ is $(x\cdot y)^1=x^1+y^1+x^2y^3+x^4y^5$, $(x\cdot y)^6=x^6+y^6+x^2y^5+x^3y^4$ and $(x\cdot y)^a=x^a+y^a$ for $a=2,\dots,5$. The lattice consists of the left translations $y\mapsto\gamma\cdot y$ by integer vectors $\gamma$ for which each of the pairs $(\gamma^1,\gamma^6)$, $(\gamma^2,\gamma^4)$ and $(\gamma^3,\gamma^5)$ is an integer combination of $(2,2)$ and $(2,-2)$. The orbifold group $\mathbb{Z}_2\times\mathbb{Z}_2$ is generated by
\begin{equation}\label{eq:orbifold}
\begin{aligned}
\theta_1&:\ y\mapsto(-y^1,-y^2,y^3+2,-y^4,y^5,-y^6-2y^4)\,, \\
\theta_2&:\ y\mapsto(-y^1-2y^3,y^2+2,-y^3,y^4,-y^5,-y^6-2y^5)\,.
\end{aligned}
\end{equation}
These are reflections combined with translations by half a lattice vector. They and their product act without fixed points, so that the quotient is smooth. The orientifold involution reverses $y^4$, $y^5$ and $y^6$, and its fixed points, together with those of its products with the elements of the orbifold group, form four disjoint O6-planes. The two-form flux has four units on the fiber torus and $4N$ units in magnitude on each of two two-tori in the base. With the normalization~\eqref{eq:Einstein} and the circumference $2\pi R_{11}$ of the M-theory circle, the scales of the solution are, at leading order as derived in Ref.~\cite{EGAPS:proof},
\begin{equation}\label{eq:scales}
\begin{gathered}
L_b=\frac{1}{4}\sqrt{\frac{3}{5N}}\,,\qquad L_T=\frac{3}{20N}\,, \\
R_{11}=\frac{9}{40\pi N^2}\,,
\end{gathered}
\end{equation}
and the diameter in Eq.~\eqref{eq:asymptotics} is that of the flat base orbifold, $2L_b$. The volume of $(M_N,g_N)$ is $3^6N^{-6}/(2^8\,5^5)$ at leading order. The Riemann curvature in the Atiyah--Hitchin regions is at least of order $R_{11}^{-2}\sim N^4$. It is of this order for the approximate solution, and the same is expected, but not proven, for the exact solution~\cite{EGAPS:proof}. Since the M2 charge is $K\sim(L_{\Lambda}/\ell_{\mathrm{P}})^6$ times the volume in AdS units, one has $L_{\Lambda}/\ell_{\mathrm{P}}\sim K^{1/6}N$, so that these regions have size $R_{11}/\ell_{\mathrm{P}}\sim K^{1/6}N^{-1}$ in Planck units. Requiring this to be large gives Eq.~\eqref{eq:validity}. The threshold in $N$ above which the theorem applies is not computed. The manifolds $M_N$ have a finite fundamental group.

\end{document}

%% file: acknowledgments.tex
We thank Tristan Collins and Daniel Junghans for useful discussions.
The work of A.A. and T.W. is supported in part by the National Science Foundation under Grant No.~PHY-2609419. 
The work of F.A. is supported by the Project ATR2023-145703 funded
by MCIN/AEI/10.13039/501100011033. 
The work of H.-D.C. is supported in part by a grant from the Simons Foundation. 
The work of N.C. is supported by the Research Foundation Flanders (FWO grant 1259125N). 
The work of G.B.D.L. is partly funded by France 2030, reference ANR-23-IACL-0006. 
The work of N.D.P. is supported in part by the INdAM-GNAMPA Project 2026, codice CUP E53C25002010001\#. 
The work of L.F. is supported by the Ministero dell’Università e della Ricerca of Italy – Avviso FIS2 grant FIS-2023-0395 (CUP B53C25001070001). 
The work of M.R. is supported by the ERC Starting Grant QGuide101042568 - StG 2021 and the Project ATR2023-145703 funded by MCIN/AEI/10.13039/501100011033. 
The work of F.R. is supported by the Research Foundation Flanders (FWO project number 12A1Q25N). 
The work of A.T. is supported by INFN.  
The work of G.T. is supported by the Research Foundation Flanders (FWO grant 12A7V27N). 
The work of M.Z. and J.V.d.V. is supported by FWO and FNRS under EOS project G0I2222N. 
The work of V.V. is supported by the World Premier International Research Center Initiative (WPI), MEXT, Japan.
The work of V.V.H. is supported by a Humboldt Research Fellowship of the Alexander von Humboldt Foundation. 
The work of T.V.R. is supported by the KU Leuven C1 grant ZKE7799C16/25/010. 
This work is supported in part by Anthropic's AI for Science program. We thank OpenAI for complimentary access to ChatGPT through the ChatGPT for Academic Researchers program.